\documentclass[aps,prl,twocolumn,superscriptaddress,groupedaddress]{revtex4}
\usepackage{graphicx,comment,float,braket,textcomp,amsmath,lipsum,appendix}  % needed for figures
\usepackage{dcolumn}   % needed for some tables
\usepackage{bm}        % for math
\usepackage{amssymb}   % for math

\usepackage{color}

\begin{document}

\title{Spectral Broadening and Compression of Tunable Few-nJ Pulses Beyond the Multi-Photon Cutoff in Bulk KGW}

\author{Tianran Li}
\email{tli5@bnl.gov}

\author{Shahzad Alam}

\author{Filippo Glerean}

\author{Albert Liu}
\email{aliu1@bnl.gov}
\affiliation{Brookhaven National Laboratory, Upton, New York, USA}

\vskip 0.25cm

\date{\today}

\begin{abstract}
    Few-nJ pulses are typically considered too weak to drive substantial nonlinear spectral broadening in bulk media. Here, we demonstrate spectral broadening in bulk KGW at wavelengths ranging from 700 nm to 900 nm and pulse energies below 50 nJ. The dependence of spectral bandwidth on input pulse energy exhibits an onset behavior whose threshold agrees well with theoretical expectations. Crossing this threshold triggers rapid spectral expansion and spatial self-cleaning, while preserving a largely parabolic temporal phase amenable to subsequent compression. Most surprisingly, the threshold decreases toward shorter wavelengths across the multi-photon absorption cutoff of 873 nm without any apparent suppression, reaching $\approx$18 nJ at 700 nm. Furthermore, we demonstrate compression of the broadened pulses, achieving a pulse duration of 57 fs from an initial duration of 129 fs. Our results highlight bulk KGW as an unusually efficient nonlinear medium for few-nJ femtosecond pulses, bridging the gap between low-energy fiber-based broadening and high-energy bulk supercontinuum generation.
\end{abstract}

\maketitle

Spectral broadening of ultrafast pulses has been a topic of longstanding interest due to its importance in broadband spectroscopy, pulse compression, and optical frequency metrology, among other wide-ranging applications \cite{Cundiff2003,Dudley2006,Travers2011}. A majority of the literature to this point has focused on supercontinuum generation \cite{Dudley2006,Dubietis2017}, in which the broadened spectrum spans a considerable part (hundreds of nanometers) of the optical spectrum. Yet a supercontinuum may not be necessary, nor even desired as a light source for many applications. In ultrafast spectroscopies, for example, stability and coherence are paramount and broadening is only required to the degree of reaching spectral features of interest.

Even to achieve moderate spectral broadening, however, $\mu$J- to mJ-scale pulse energies are necessary for most bulk media \cite{Bradler2009,Dubietis2017}. This requirement implies the use of laser amplifiers, which adds size, and cost to experiments while decreasing performance (noise, data acquisition rates, etc.). At lower energies, broadening with nJ-scale pulses is almost always achieved by confining the light with photonic crystal fibers \cite{Dudley2006} or waveguides \cite{Bres2023}, which introduce their own unique challenges such as experimental complexity, alignment sensitivity, and noise. Straightforward methods to broaden nJ-scale pulses with bulk media are therefore of significant practical importance.

Very recent studies by Marčiulionytė et al. \cite{Marciulionyte2023_1,Marciulionyte2023_2,Marc2024} have identified potassium gadolinium tungstate (KGW) as a promising bulk material for low-threshold supercontinuum generation at a wavelength of $\approx$1030 nm. With 210 fs pulse duration at a 2 MHz repetition rate \cite{Marciulionyte2023_1} a threshold pulse energy of 120 nJ was observed for supercontinuum generation, while for 75 fs pulse duration at a 76 MHz reptition rate \cite{Marciulionyte2023_2} this threshold pulse energy decreased to 64 nJ. A previous study \cite{Bradler2009} also reported spectral broadening with 7 fs, 16 nJ pulses under tight focusing conditions, albeit justified solely by the observation of conical emission. With these observations, along with the quadratic scaling of threshold peak power with wavelength, one could expect KGW to support significant spectral broadening even for few-nJ (i.e. $<$ 50 nJ) pulses at shorter wavelengths.

\begin{figure}[b]
    \centering
    \includegraphics[width=0.5\textwidth]{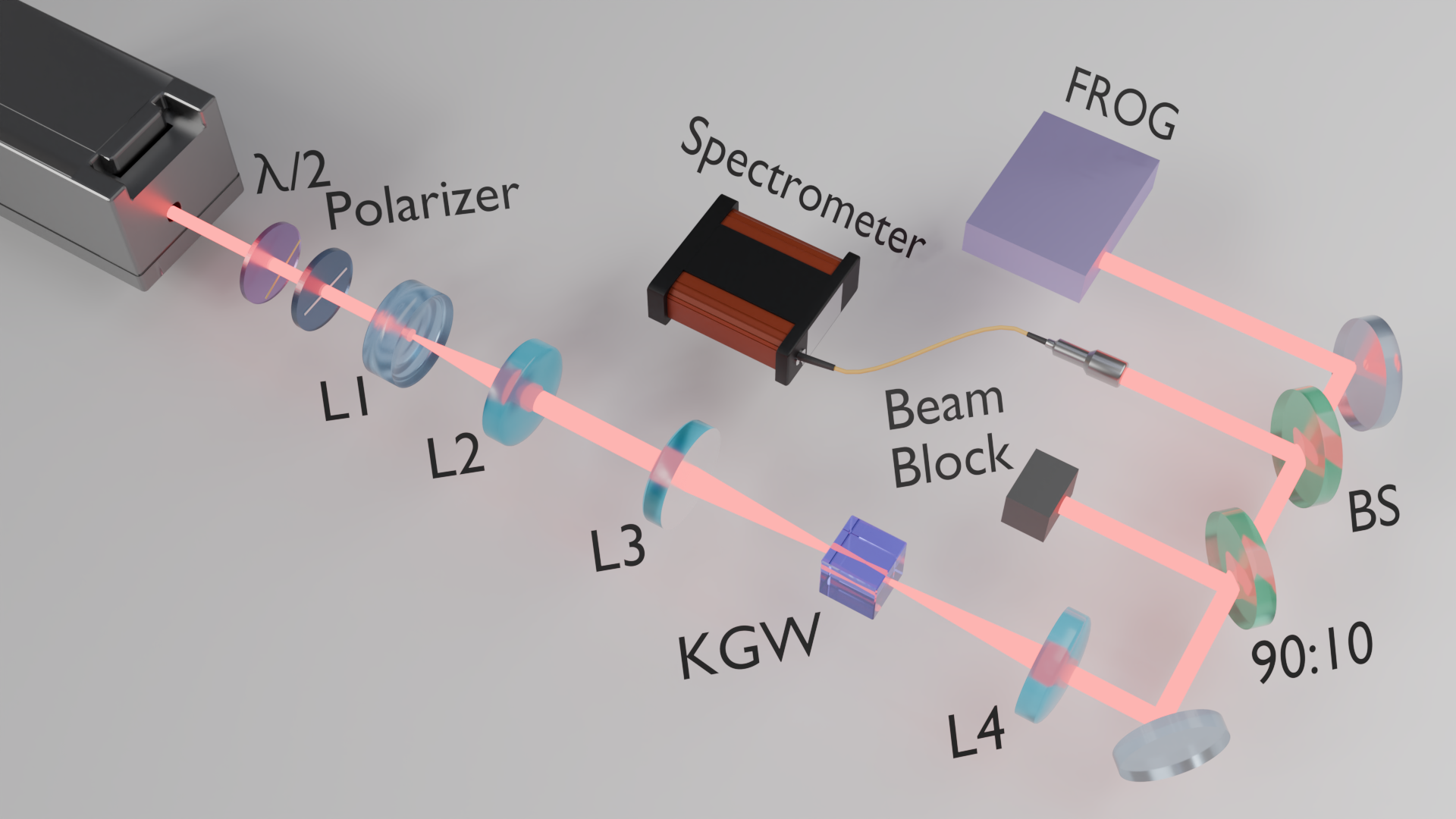}
    \caption{Experimental setup for broadening and characterizing pulses from a commercial laser system (Coherent Discovery NX). An initial 3:5 telescope consisting of two lenses L1 ($f = 75$ mm) and L2 ($f = 125$ mm) expands the beam diameter to 2.3 mm (FWHM). A third lens L3 ($f = 100$ mm)focuses the beam into a 10-mm-long b-cut KGW crystal (EKSMA Optics). The output is then recollimated by a fourth lens L4 ($f = 100$ mm) and split by a 90:10 beamsplitter. The 90\% portion is directed into a beam dump, and the remainder is directed into a spectrometer using a beam sampler (BS) and a home-built SHG-FROG setup.}
    \label{Fig1}
\end{figure}

Here, we report the observation of ultra-low threshold spectral broadening of few-nJ pulses in KGW under routine experimental conditions. The experimental setup is shown in Figure~\ref{Fig1}, beginning with optical pulses sourced from a commercial laser system (Coherent Discovery NX) at an 80 MHz repetition rate, with a pulse duration of approximately 100 fs across the wavelength tuning range. Our initial attempts with the direct output of the laser yielded minimal broadening under a variety of focusing conditions. We therefore expand the output beam with an initial 3:5 telescope, increasing the beam diameter from 1.4 mm (FWHM) to 2.3 mm (FWHM). The larger beam is then focused by a lens ($f = 100$ mm) to a focal spot size of 33 $\mu$m onto the front face of a 10 mm long undoped b-cut KGW crystal. After passing through the crystal, the beam is recollimated by another lens ($f = 100$ mm) for characterization.

\begin{figure}[t]
    \centering
    \includegraphics[width=0.4\textwidth]{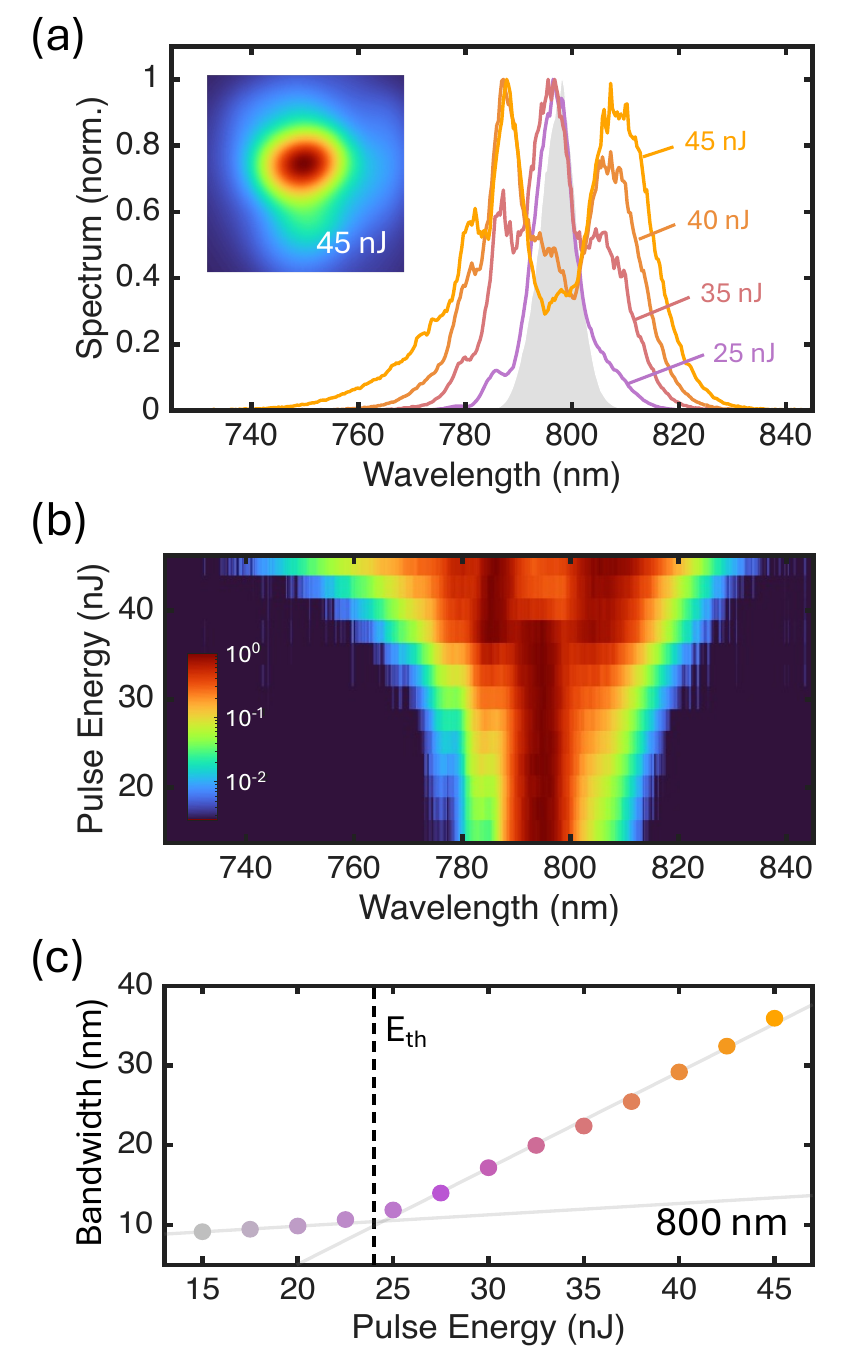}
    \caption{(a) Representative broadened spectra at a center wavelength of 800 nm for varying input pulse energy as indicated. Shaded gray area shows the input pulse spectrum. The output far-field spatial mode for an input pulse energy of 45 nJ is plotted inset. (b) Spectral broadening plotted on a logarithmic scale. (c) Spectral bandwidth (defined as the wavelength range that encloses 75\% of the total peak area) as a function of input pulse energy. An onset behavior is observed as indicated by linear fits (gray lines) at low and high pulse energies, which agrees well with the theoretical threshold for filamentation $E_{th} = 24$ nJ.}
    \label{Fig2}
\end{figure}

In Figure~\ref{Fig2}a, we show the results of broadening at a representative wavelength of 800 nm. Even on a linear scale, significant broadening is evident compared to the input pulse spectrum (shaded gray curve). At the lowest pulse energies (e.g. 25 nJ), shoulders appear on either side of the input spectrum that indicate the onset of nonlinear broadening. As pulse energy increases, these shoulders grow and eventually become the dominant features of the spectrum at the expense of spectral weight at the fundamental frequency \cite{Wang1994,Rothenberg1992}. The spatial mode quality is excellent after exiting the KGW crystal (in fact improving from the input spatial mode \cite{Prade2006,Couairon2007}), as shown by the far-field beam profile inset in Figure~\ref{Fig2}a and in the Supporting Information for the highest pulse energy of 45 nJ. For clarity the spectra are plotted in Figure~\ref{Fig2}b as a function of pulse energy on a logarithmic scale, which exhibits a smooth evolution of the spectrum with increasing pulse energy from a single- to double-peak structure.

To quantify broadening for such irregular peak lineshapes, we define the spectral bandwidth as the wavelength range around the center wavelength that encloses 75\% of the total peak area. Note that in the case of a Gaussian spectrum this width is very nearly the FWHM, which encloses 76\% of the peak area. The bandwidth is plotted as a function of pump pulse energy in Figure~\ref{Fig2}c, which exhibits minimal broadening between 15 nJ and 25 nJ, but increases rapidly for pulse energies beyond 25 nJ. To understand this threshold behavior, we recall the well-known peak power requirement for filamentation \cite{Couairon2007}:
\begin{align}\label{eq_ThresholdPower}
    P_{th} = \frac{3.77\lambda^2}{8\pi n_0n_2}
\end{align}
Using the linear and nonlinear refractive indices $n_0 = 2$ \cite{Pujol1999} and $n_2 = 2\times10^{-15}$ $\text{cm}^2/\text{W}$ \cite{Major2003} for undoped KGW, we can multiply equation (\ref{eq_ThresholdPower}) by the input pulse duration of 100 fs to obtain threshold pulse energies ranging from 18 nJ (700 nm) to 30 nJ (900 nm). The value of $E_{th} = 24$ nJ at 800 nm agrees well with the experimentally observed threshold shown in Figure~\ref{Fig2}c.

We also demonstrate the stability of the broadened output by measuring spectra as a function of time with a pulse energy of 45 nJ. Sets of spectra are measured at 10 millisecond intervals over 5 seconds and 5 second intervals over 2 hours, both of which are plotted in the Supplemental Information. In both cases the spectrum remains very stable, and no degradation of the KGW crystal was observed. We emphasize that such stable broadening with a single 10 mm long bulk crystal is enabled by the low pulse energies used here, in contrast to the multi-plate broadening schemes \cite{Lu2014} necessary at higher pulse energies.

\begin{figure}[h]
    \centering
    \includegraphics[width=0.37\textwidth]{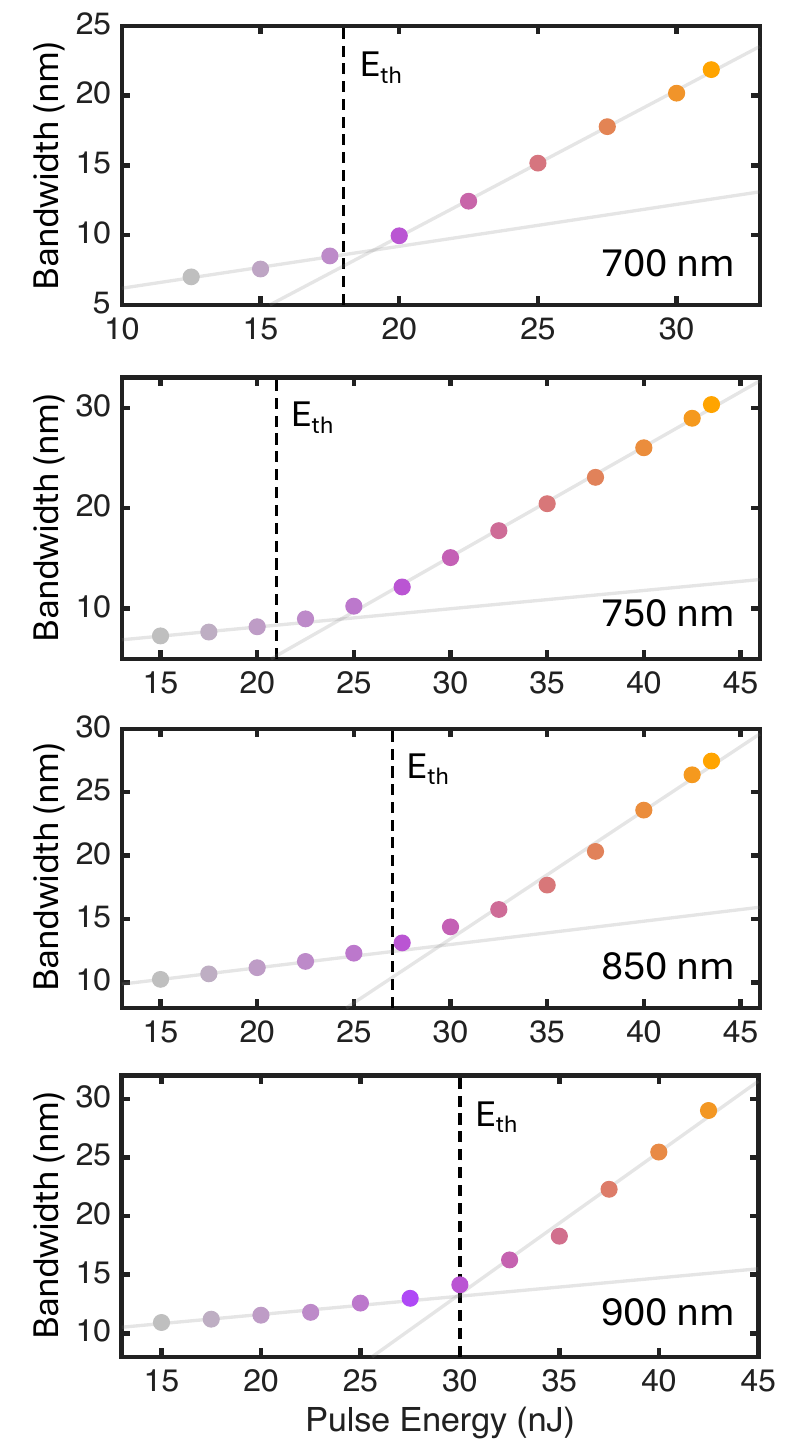}
    \caption{Spectral bandwidth as a function of input pulse energy for other wavelengths as indicated. Threshold behavior is observed for all wavelengths, and agree well with the theoretical threshold energies $E_{th} = 18$ nJ (700 nm), 21 nJ (750 nm), 27 nJ (850 nm), and 30 nJ (900 nm).}
    \label{Fig4}
\end{figure}

\begin{figure}[b]
    \centering
    \includegraphics[width=0.35\textwidth]{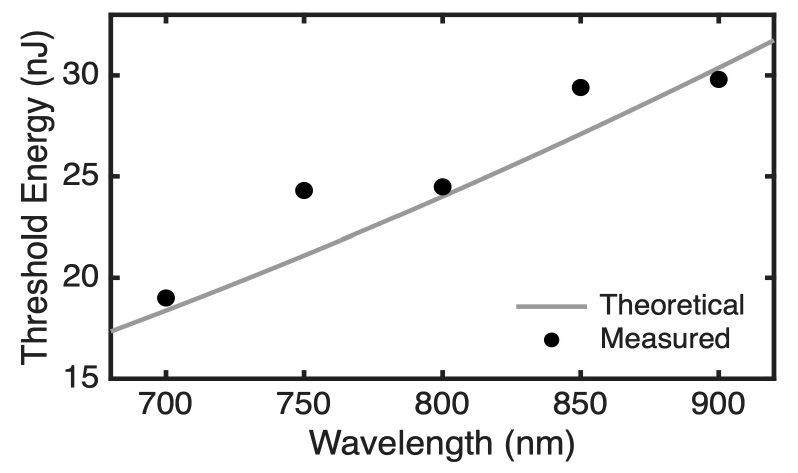}
    \caption{Comparison between the measured broadening thresholds (taken as the intercept of the low-energy and high-energy fit lines) for each wavelength and the theoretical expectation calculated using equation (\ref{eq_ThresholdPower}).}
    \label{Fig5}
\end{figure}

Having presented a thorough characterization of spectral broadening at a center wavelength of 800 nm, we repeat these experiments for a broader range of wavelengths ranging from 700 nm to 900 nm (extended data is presented in the Supporting Information). Figure~\ref{Fig4} shows the spectral bandwidth as a function of input pulse energy for each wavelength, which all exhibit the same threshold behavior observed at 800 nm. The observed threshold pulse energy (taken as the intercept of the low-energy and high-energy fit lines) decreases with decreasing wavelength, as predicted by the $\lambda^2$ scaling in equation (\ref{eq_ThresholdPower}), and a comparison between the two are plotted in Figure~\ref{Fig5}. We remark that these wavelengths cross the well-known $E_g/3 = 1.42$ eV (873 nm) \cite{Selivanov2006} cutoff wavelength for spectral broadening \cite{Brodeur1998}, indicating that broadening in KGW is robust against multiphoton absorption and should be even more efficient at shorter wavelengths. At wavelengths longer than 900 nm, the threshold becomes comparable and ultimately exceeds the maximum output power of our laser system, and only subtle broadening is observed. 

Finally, we characterize the broadened pulses in the time domain using a home-built second-harmonic-generation frequency-resolved optical gating (SHG-FROG) setup with a 75-$\mu$m-thick BBO crystal. In the Supplemental Information we compare the measured and reconstructed SHG-FROG traces together with the retrieved intensity profiles and phase in time. Below the threshold energy we observed little change in the temporal profile besides a subtle broadening. Upon crossing the threshold energy, however, the temporal profile begins to distort as shown for an energy of 25 nJ. At an energy of 35 nJ, we find that the initial distortion heralded formation of two sub-pulses, a typical behavior that accompanies filamentation \cite{Rothenberg1992,Couairon2007}, which becomes three sub-pulses at the highest energy of 45 nJ. Such pulse-splitting was observed by Marčiulionytė et al. \cite{Marciulionyte2023_2} at 1038 nm wavelength, suggesting that such pulse-splitting behavior is independent of input wavelength. We note that they observed two-pulse and three-pulse profiles at much higher pulse energies of 64 nJ and 84 nJ, which can be attributed to the higher filamentation threshold at longer wavelengths. 

\begin{figure}[t]
    \centering
    \includegraphics[width=0.41\textwidth]{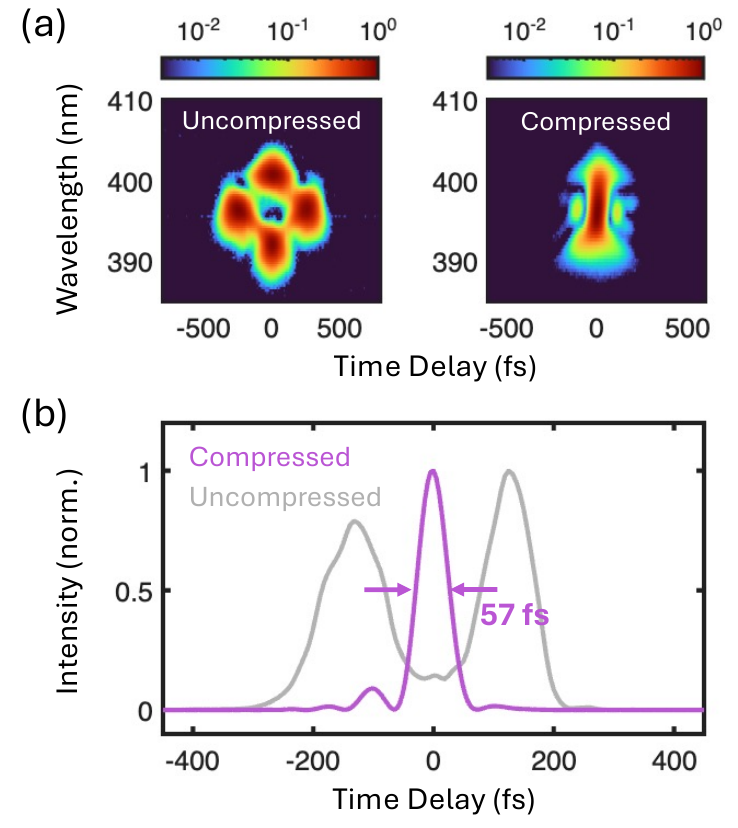}
    \caption{(a) SHG-FROG traces for broadened pulses (800 nm, input pulse energy of 45 nJ) before and after pulse compression. (b) Comparison of the temporal profiles retrieved from the traces in (a), before and after compression. The double-pulse resulting from broadening is compressed to a single pulse of duration 57 fs (full-width at half maximum). We note that the data in this figure were taken with a replacement laser head that produced longer pulses (129 fs), resulting in a slightly reduced degree of spectral broadening compared to equivalent pulse energy in Figure~\ref{Fig2}.}
    \label{Fig3}
\end{figure}

The spectral phase is parabolic across the pulse for all pulse energies, indicating that the broadened pulses can potentially be compressed straightforwardly \cite{Tomlinson1984}. To explore this possibility, we direct the pulses into a single-prism pulse compressor \cite{Akturk2006} that compensates the dominant second-order dispersion induced by the broadening process. In Figure~\ref{Fig3}a we plot SHG-FROG traces for the broadened pulse before and after compression, for an input pulse energy of 45 nJ. We note that these measurements in Figure~\ref{Fig3} were performed using a replacement laser head that produced somewhat longer pulses (129 fs), resulting in a slightly reduced degree of spectral broadening under otherwise identical experimental conditions. The reconstructed temporal profiles are compared in Figure~\ref{Fig3}b, in which a compressed pulse duration of 57 fs (full-width at half maximum) is observed. The presence of uncompensated third-order dispersion prevents compression to the transform limit of 44 fs, as evidenced by the presence of an asymmetric satellite peak.

In conclusion, we have demonstrated and characterized spectral broadening in the bulk crystal KGW at varied wavelengths across the filamentation threshold. The broadened output exhibits excellent characteristics, including a symmetric spatial mode, temporal compressibility, and low broadening thresholds across a wide range of wavelengths. We have also demonstrated compression of the broadened pulses using a single-prism compressor, achieving a pulse duration of 57 fs from an initial duration of 129 fs. We observe an increase in broadening efficiency with decreasing wavelength, unimpeded by multi-photon absorption \cite{Brodeur1998}, suggesting that KGW likely provides even better performance at visible wavelengths and will be the subject of future work. Our results, which push the performance of spectral broadening in a bulk material down to the regime of routine pulse durations and few-nJ pulse energies, has immediate applications in oscillator-driven ultrafast spectroscopies, broadband pulse generation, and ultrafast pulse compression.

\section{Acknowledgments}

The experimental research leading to these results was primarily supported by the U.S. Department of Energy (DOE), Office of Basic Energy Sciences (BES) under Contract No. DOE-SC0012704 and Early Career Research Program funding under Award No. DE-SCL0000030. T. Li was supported by the Laboratory Directed Research and Development Grant (LDRD \#25-044) from Brookhaven National Laboratory.

%\bibliography{KGWBroadening}

\begin{thebibliography}{20}
\expandafter\ifx\csname natexlab\endcsname\relax\def\natexlab#1{#1}\fi
\expandafter\ifx\csname bibnamefont\endcsname\relax
  \def\bibnamefont#1{#1}\fi
\expandafter\ifx\csname bibfnamefont\endcsname\relax
  \def\bibfnamefont#1{#1}\fi
\expandafter\ifx\csname citenamefont\endcsname\relax
  \def\citenamefont#1{#1}\fi
\expandafter\ifx\csname url\endcsname\relax
  \def\url#1{\texttt{#1}}\fi
\expandafter\ifx\csname urlprefix\endcsname\relax\def\urlprefix{URL }\fi
\providecommand{\bibinfo}[2]{#2}
\providecommand{\eprint}[2][]{\url{#2}}

\bibitem[{\citenamefont{Cundiff and Ye}(2003)}]{Cundiff2003}
\bibinfo{author}{\bibfnamefont{S.~T.} \bibnamefont{Cundiff}} \bibnamefont{and} \bibinfo{author}{\bibfnamefont{J.}~\bibnamefont{Ye}}, \bibinfo{journal}{Rev. Mod. Phys.} \textbf{\bibinfo{volume}{75}}, \bibinfo{pages}{325} (\bibinfo{year}{2003}), \urlprefix\url{https://link.aps.org/doi/10.1103/RevModPhys.75.325}.

\bibitem[{\citenamefont{Dudley et~al.}(2006)\citenamefont{Dudley, Genty, and Coen}}]{Dudley2006}
\bibinfo{author}{\bibfnamefont{J.~M.} \bibnamefont{Dudley}}, \bibinfo{author}{\bibfnamefont{G.}~\bibnamefont{Genty}}, \bibnamefont{and} \bibinfo{author}{\bibfnamefont{S.}~\bibnamefont{Coen}}, \bibinfo{journal}{Rev. Mod. Phys.} \textbf{\bibinfo{volume}{78}}, \bibinfo{pages}{1135} (\bibinfo{year}{2006}), \urlprefix\url{https://link.aps.org/doi/10.1103/RevModPhys.78.1135}.

\bibitem[{\citenamefont{Travers et~al.}(2011)\citenamefont{Travers, Chang, Nold, Joly, and Russell}}]{Travers2011}
\bibinfo{author}{\bibfnamefont{J.~C.} \bibnamefont{Travers}}, \bibinfo{author}{\bibfnamefont{W.}~\bibnamefont{Chang}}, \bibinfo{author}{\bibfnamefont{J.}~\bibnamefont{Nold}}, \bibinfo{author}{\bibfnamefont{N.~Y.} \bibnamefont{Joly}}, \bibnamefont{and} \bibinfo{author}{\bibfnamefont{P.~S.~J.} \bibnamefont{Russell}}, \bibinfo{journal}{J. Opt. Soc. Am. B} \textbf{\bibinfo{volume}{28}}, \bibinfo{pages}{A11} (\bibinfo{year}{2011}), \urlprefix\url{https://opg.optica.org/josab/abstract.cfm?URI=josab-28-12-A11}.

\bibitem[{\citenamefont{Dubietis et~al.}(2017)\citenamefont{Dubietis, Tamošauskas, Šuminas, Jukna, and Couairon}}]{Dubietis2017}
\bibinfo{author}{\bibfnamefont{A.}~\bibnamefont{Dubietis}}, \bibinfo{author}{\bibfnamefont{G.}~\bibnamefont{Tamošauskas}}, \bibinfo{author}{\bibfnamefont{R.}~\bibnamefont{Šuminas}}, \bibinfo{author}{\bibfnamefont{V.}~\bibnamefont{Jukna}}, \bibnamefont{and} \bibinfo{author}{\bibfnamefont{A.}~\bibnamefont{Couairon}}, \bibinfo{journal}{Lith. J. Phys.} \textbf{\bibinfo{volume}{57}}, \bibinfo{pages}{113} (\bibinfo{year}{2017}), \urlprefix\url{https://doi.org/10.3952/physics.v57i3.3541}.

\bibitem[{\citenamefont{Bradler et~al.}(2009)\citenamefont{Bradler, Baum, and Riedle}}]{Bradler2009}
\bibinfo{author}{\bibfnamefont{M.}~\bibnamefont{Bradler}}, \bibinfo{author}{\bibfnamefont{P.}~\bibnamefont{Baum}}, \bibnamefont{and} \bibinfo{author}{\bibfnamefont{E.}~\bibnamefont{Riedle}}, \bibinfo{journal}{Applied Physics B} \textbf{\bibinfo{volume}{97}}, \bibinfo{pages}{561} (\bibinfo{year}{2009}), ISSN \bibinfo{issn}{1432-0649}, \urlprefix\url{https://doi.org/10.1007/s00340-009-3699-1}.

\bibitem[{\citenamefont{Brès et~al.}(2023)\citenamefont{Brès, Torre, Grassani, Brasch, Grillet, and Monat}}]{Bres2023}
\bibinfo{author}{\bibfnamefont{C.-S.} \bibnamefont{Brès}}, \bibinfo{author}{\bibfnamefont{A.~D.} \bibnamefont{Torre}}, \bibinfo{author}{\bibfnamefont{D.}~\bibnamefont{Grassani}}, \bibinfo{author}{\bibfnamefont{V.}~\bibnamefont{Brasch}}, \bibinfo{author}{\bibfnamefont{C.}~\bibnamefont{Grillet}}, \bibnamefont{and} \bibinfo{author}{\bibfnamefont{C.}~\bibnamefont{Monat}}, \bibinfo{journal}{Nanophotonics} \textbf{\bibinfo{volume}{12}}, \bibinfo{pages}{1199} (\bibinfo{year}{2023}), \urlprefix\url{https://doi.org/10.1515/nanoph-2022-0749}.

\bibitem[{\citenamefont{Mar\v{c}iulionyt\.{e} et~al.}(2023{\natexlab{a}})\citenamefont{Mar\v{c}iulionyt\.{e}, Reggui, Tamo\v{s}auskas, and Dubietis}}]{Marciulionyte2023_1}
\bibinfo{author}{\bibfnamefont{V.}~\bibnamefont{Mar\v{c}iulionyt\.{e}}}, \bibinfo{author}{\bibfnamefont{K.}~\bibnamefont{Reggui}}, \bibinfo{author}{\bibfnamefont{G.}~\bibnamefont{Tamo\v{s}auskas}}, \bibnamefont{and} \bibinfo{author}{\bibfnamefont{A.}~\bibnamefont{Dubietis}}, \bibinfo{journal}{Opt. Express} \textbf{\bibinfo{volume}{31}}, \bibinfo{pages}{20377} (\bibinfo{year}{2023}{\natexlab{a}}), \urlprefix\url{https://opg.optica.org/oe/abstract.cfm?URI=oe-31-12-20377}.

\bibitem[{\citenamefont{Mar\v{c}iulionyt\.{e} et~al.}(2023{\natexlab{b}})\citenamefont{Mar\v{c}iulionyt\.{e}, Banys, Vengelis, Grigutis, Tamo\v{s}auskas, and Dubietis}}]{Marciulionyte2023_2}
\bibinfo{author}{\bibfnamefont{V.}~\bibnamefont{Mar\v{c}iulionyt\.{e}}}, \bibinfo{author}{\bibfnamefont{J.}~\bibnamefont{Banys}}, \bibinfo{author}{\bibfnamefont{J.}~\bibnamefont{Vengelis}}, \bibinfo{author}{\bibfnamefont{R.}~\bibnamefont{Grigutis}}, \bibinfo{author}{\bibfnamefont{G.}~\bibnamefont{Tamo\v{s}auskas}}, \bibnamefont{and} \bibinfo{author}{\bibfnamefont{A.}~\bibnamefont{Dubietis}}, \bibinfo{journal}{Opt. Lett.} \textbf{\bibinfo{volume}{48}}, \bibinfo{pages}{4609} (\bibinfo{year}{2023}{\natexlab{b}}), \urlprefix\url{https://opg.optica.org/ol/abstract.cfm?URI=ol-48-17-4609}.

\bibitem[{\citenamefont{Marčiulionytė et~al.}(2024)\citenamefont{Marčiulionytė, Banys, Vengelis, Tamošauskas, and Dubietis}}]{Marc2024}
\bibinfo{author}{\bibfnamefont{V.}~\bibnamefont{Marčiulionytė}}, \bibinfo{author}{\bibfnamefont{J.}~\bibnamefont{Banys}}, \bibinfo{author}{\bibfnamefont{J.}~\bibnamefont{Vengelis}}, \bibinfo{author}{\bibfnamefont{G.}~\bibnamefont{Tamošauskas}}, \bibnamefont{and} \bibinfo{author}{\bibfnamefont{A.}~\bibnamefont{Dubietis}}, \bibinfo{journal}{Photonics} \textbf{\bibinfo{volume}{11}} (\bibinfo{year}{2024}), ISSN \bibinfo{issn}{2304-6732}, \urlprefix\url{https://www.mdpi.com/2304-6732/11/4/386}.

\bibitem[{\citenamefont{Wang et~al.}(1994)\citenamefont{Wang, Liu, Liu, Ho, and Alfano}}]{Wang1994}
\bibinfo{author}{\bibfnamefont{Q.~Z.} \bibnamefont{Wang}}, \bibinfo{author}{\bibfnamefont{Q.~D.} \bibnamefont{Liu}}, \bibinfo{author}{\bibfnamefont{D.}~\bibnamefont{Liu}}, \bibinfo{author}{\bibfnamefont{P.~P.} \bibnamefont{Ho}}, \bibnamefont{and} \bibinfo{author}{\bibfnamefont{R.~R.} \bibnamefont{Alfano}}, \bibinfo{journal}{J. Opt. Soc. Am. B} \textbf{\bibinfo{volume}{11}}, \bibinfo{pages}{1084} (\bibinfo{year}{1994}), \urlprefix\url{https://opg.optica.org/josab/abstract.cfm?URI=josab-11-6-1084}.

\bibitem[{\citenamefont{Rothenberg}(1992)}]{Rothenberg1992}
\bibinfo{author}{\bibfnamefont{J.~E.} \bibnamefont{Rothenberg}}, \bibinfo{journal}{Opt. Lett.} \textbf{\bibinfo{volume}{17}}, \bibinfo{pages}{583} (\bibinfo{year}{1992}), \urlprefix\url{https://opg.optica.org/ol/abstract.cfm?URI=ol-17-8-583}.

\bibitem[{\citenamefont{Prade et~al.}(2006)\citenamefont{Prade, Franco, Mysyrowicz, Couairon, Buersing, Eberle, Krenz, Seiffer, and Vasseur}}]{Prade2006}
\bibinfo{author}{\bibfnamefont{B.}~\bibnamefont{Prade}}, \bibinfo{author}{\bibfnamefont{M.}~\bibnamefont{Franco}}, \bibinfo{author}{\bibfnamefont{A.}~\bibnamefont{Mysyrowicz}}, \bibinfo{author}{\bibfnamefont{A.}~\bibnamefont{Couairon}}, \bibinfo{author}{\bibfnamefont{H.}~\bibnamefont{Buersing}}, \bibinfo{author}{\bibfnamefont{B.}~\bibnamefont{Eberle}}, \bibinfo{author}{\bibfnamefont{M.}~\bibnamefont{Krenz}}, \bibinfo{author}{\bibfnamefont{D.}~\bibnamefont{Seiffer}}, \bibnamefont{and} \bibinfo{author}{\bibfnamefont{O.}~\bibnamefont{Vasseur}}, \bibinfo{journal}{Opt. Lett.} \textbf{\bibinfo{volume}{31}}, \bibinfo{pages}{2601} (\bibinfo{year}{2006}), \urlprefix\url{https://opg.optica.org/ol/abstract.cfm?URI=ol-31-17-2601}.

\bibitem[{\citenamefont{Couairon and Mysyrowicz}(2007)}]{Couairon2007}
\bibinfo{author}{\bibfnamefont{A.}~\bibnamefont{Couairon}} \bibnamefont{and} \bibinfo{author}{\bibfnamefont{A.}~\bibnamefont{Mysyrowicz}}, \bibinfo{journal}{Physics Reports} \textbf{\bibinfo{volume}{441}}, \bibinfo{pages}{47} (\bibinfo{year}{2007}), ISSN \bibinfo{issn}{0370-1573}, \urlprefix\url{https://www.sciencedirect.com/science/article/pii/S037015730700021X}.

\bibitem[{\citenamefont{Pujol et~al.}(1999)\citenamefont{Pujol, Rico, Zaldo, Sol{\'e}, Nikolov, Solans, Aguil{\'o}, and D{\'i}az}}]{Pujol1999}
\bibinfo{author}{\bibfnamefont{M.~C.} \bibnamefont{Pujol}}, \bibinfo{author}{\bibfnamefont{M.}~\bibnamefont{Rico}}, \bibinfo{author}{\bibfnamefont{C.}~\bibnamefont{Zaldo}}, \bibinfo{author}{\bibfnamefont{R.}~\bibnamefont{Sol{\'e}}}, \bibinfo{author}{\bibfnamefont{V.}~\bibnamefont{Nikolov}}, \bibinfo{author}{\bibfnamefont{X.}~\bibnamefont{Solans}}, \bibinfo{author}{\bibfnamefont{M.}~\bibnamefont{Aguil{\'o}}}, \bibnamefont{and} \bibinfo{author}{\bibfnamefont{F.}~\bibnamefont{D{\'i}az}}, \bibinfo{journal}{Applied Physics B} \textbf{\bibinfo{volume}{68}}, \bibinfo{pages}{187} (\bibinfo{year}{1999}), ISSN \bibinfo{issn}{1432-0649}, \urlprefix\url{https://doi.org/10.1007/s003400050605}.

\bibitem[{\citenamefont{Major et~al.}(2003)\citenamefont{Major, Nikolakakos, Aitchison, Ferguson, Langford, and Smith}}]{Major2003}
\bibinfo{author}{\bibfnamefont{A.}~\bibnamefont{Major}}, \bibinfo{author}{\bibfnamefont{I.}~\bibnamefont{Nikolakakos}}, \bibinfo{author}{\bibfnamefont{J.~S.} \bibnamefont{Aitchison}}, \bibinfo{author}{\bibfnamefont{A.~I.} \bibnamefont{Ferguson}}, \bibinfo{author}{\bibfnamefont{N.}~\bibnamefont{Langford}}, \bibnamefont{and} \bibinfo{author}{\bibfnamefont{P.~W.~E.} \bibnamefont{Smith}}, \bibinfo{journal}{Applied Physics B} \textbf{\bibinfo{volume}{77}}, \bibinfo{pages}{433} (\bibinfo{year}{2003}), ISSN \bibinfo{issn}{1432-0649}, \urlprefix\url{https://doi.org/10.1007/s00340-003-1252-1}.

\bibitem[{\citenamefont{Lu et~al.}(2014)\citenamefont{Lu, Tsou, Chen, Chen, Cheng, Yang, Chen, Hsu, and Kung}}]{Lu2014}
\bibinfo{author}{\bibfnamefont{C.-H.} \bibnamefont{Lu}}, \bibinfo{author}{\bibfnamefont{Y.-J.} \bibnamefont{Tsou}}, \bibinfo{author}{\bibfnamefont{H.-Y.} \bibnamefont{Chen}}, \bibinfo{author}{\bibfnamefont{B.-H.} \bibnamefont{Chen}}, \bibinfo{author}{\bibfnamefont{Y.-C.} \bibnamefont{Cheng}}, \bibinfo{author}{\bibfnamefont{S.-D.} \bibnamefont{Yang}}, \bibinfo{author}{\bibfnamefont{M.-C.} \bibnamefont{Chen}}, \bibinfo{author}{\bibfnamefont{C.-C.} \bibnamefont{Hsu}}, \bibnamefont{and} \bibinfo{author}{\bibfnamefont{A.~H.} \bibnamefont{Kung}}, \bibinfo{journal}{Optica} \textbf{\bibinfo{volume}{1}}, \bibinfo{pages}{400} (\bibinfo{year}{2014}), \urlprefix\url{https://opg.optica.org/optica/abstract.cfm?URI=optica-1-6-400}.

\bibitem[{\citenamefont{Selivanov et~al.}(2006)\citenamefont{Selivanov, Denisov, Kuleshov, and Yumashev}}]{Selivanov2006}
\bibinfo{author}{\bibfnamefont{A.~G.} \bibnamefont{Selivanov}}, \bibinfo{author}{\bibfnamefont{I.~A.} \bibnamefont{Denisov}}, \bibinfo{author}{\bibfnamefont{N.~V.} \bibnamefont{Kuleshov}}, \bibnamefont{and} \bibinfo{author}{\bibfnamefont{K.~V.} \bibnamefont{Yumashev}}, \bibinfo{journal}{Applied Physics B} \textbf{\bibinfo{volume}{83}}, \bibinfo{pages}{61} (\bibinfo{year}{2006}), ISSN \bibinfo{issn}{1432-0649}, \urlprefix\url{https://doi.org/10.1007/s00340-005-2098-5}.

\bibitem[{\citenamefont{Brodeur and Chin}(1998)}]{Brodeur1998}
\bibinfo{author}{\bibfnamefont{A.}~\bibnamefont{Brodeur}} \bibnamefont{and} \bibinfo{author}{\bibfnamefont{S.~L.} \bibnamefont{Chin}}, \bibinfo{journal}{Phys. Rev. Lett.} \textbf{\bibinfo{volume}{80}}, \bibinfo{pages}{4406} (\bibinfo{year}{1998}), \urlprefix\url{https://link.aps.org/doi/10.1103/PhysRevLett.80.4406}.

\bibitem[{\citenamefont{Tomlinson et~al.}(1984)\citenamefont{Tomlinson, Stolen, and Shank}}]{Tomlinson1984}
\bibinfo{author}{\bibfnamefont{W.~J.} \bibnamefont{Tomlinson}}, \bibinfo{author}{\bibfnamefont{R.~H.} \bibnamefont{Stolen}}, \bibnamefont{and} \bibinfo{author}{\bibfnamefont{C.~V.} \bibnamefont{Shank}}, \bibinfo{journal}{J. Opt. Soc. Am. B} \textbf{\bibinfo{volume}{1}}, \bibinfo{pages}{139} (\bibinfo{year}{1984}), \urlprefix\url{https://opg.optica.org/josab/abstract.cfm?URI=josab-1-2-139}.

\bibitem[{\citenamefont{Akturk et~al.}(2006)\citenamefont{Akturk, Gu, Kimmel, and Trebino}}]{Akturk2006}
\bibinfo{author}{\bibfnamefont{S.}~\bibnamefont{Akturk}}, \bibinfo{author}{\bibfnamefont{X.}~\bibnamefont{Gu}}, \bibinfo{author}{\bibfnamefont{M.}~\bibnamefont{Kimmel}}, \bibnamefont{and} \bibinfo{author}{\bibfnamefont{R.}~\bibnamefont{Trebino}}, \bibinfo{journal}{Opt. Express} \textbf{\bibinfo{volume}{14}}, \bibinfo{pages}{10101} (\bibinfo{year}{2006}), \urlprefix\url{https://opg.optica.org/oe/abstract.cfm?URI=oe-14-21-10101}.

\end{thebibliography}

\end{document}